# Reliability and stability of EEG features commonly used to predict neurodevelopmental outcomes

**Roman Kessler[1], Michael A Skeide[1]**

[1]Institute of Child and Adolescent Psychiatry, Kiel University, Kiel, Germany,

Corresponding author: Roman Kessler, roman.kessler@uksh.de

## Abstract

Features obtained from electroencephalography (EEG) need to be reliable within participants and to discriminate between participants to qualify as clinically relevant predictors of neurodevelopmental outcomes. Little is currently known about how reliability differs between commonly used experimental paradigms, such as visual evoked potentials, auditory oddball tasks, or face perception tasks. Moreover, it is unknown whether amplitude-related features obtained from classical event-related potentials (ERPs) are outperformed in terms of reliability by features derived from resting-state recordings, including power spectra, microstate analyses, or canonical time-series characteristics (catch22). To close these research gaps, we analyzed EEG data sets of over one thousand participants from the Healthy Brain and Child Development (HBCD) cohort, with a focus on the first year of life. Specifically, we scrutinized split-half reliability, long-term stability, and discriminability of the different electrophysiological markers. Our results suggest that simple power-spectral features derived from a resting-state experiment outperformed classical ERPs and microstate features in terms of reliability, long-term stability, and discriminability, followed by catch22-derived features. However, long-term stability was low across features, indicating that stable electrophysiological traits have not yet formed in early life or are not identifiable in such short experimental sessions. Lastly, features closely related to data quality were among the most reliable features. Our work advocates for a reliability-based feature selection approach, offering a decision framework for selecting EEG measures to predict later typical and clinical outcomes.

## Introduction

The sine qua non of an electrophysiological feature for individual-level prediction is its reliability. Recent studies leverage large numbers of participants to extract neuroimaging features as psychophysiological indices — sometimes termed biomarkers — of diverse clinical outcomes, often in a psychiatric context (Teutenberg et al., 2026). Similarly, large-scale developmental studies collect electrophysiological or hemodynamic features to unveil indices of typical or clinical development (Casey et al., 2018; Volkow et al., 2024). For instance, spectral power of the electroencephalogram (EEG) in certain frequency bands has been related to working memory, attention, mental health, and learning disorders in infants, or to the risk for substance dependence (Banaschewski & Brandeis, 2007; Norton et al., 2021). Likewise, features derived from event-related potentials (ERPs) have been used to predict language impairment, autism, or attention deficit hyperactivity disorder (Banaschewski & Brandeis, 2007). In this context, EEG provides a relatively cheap and efficient way to collect neural features and is better tolerated by young participants than other imaging modalities. However, the experimental time in younger cohorts is drastically reduced, affecting data quality and effect sizes compared to adult cohorts (Hervé et al., 2022; Leach et al., 2020). This leads to the question on how reliable these features are in the first place.

The current study closes this gap by analyzing the reliability and stability of EEG features derived from the Healthy Brain and Child Development study (HBCD, Volkow et al., 2024), an ongoing, longitudinal, multicenter study, while focusing on the sessions at ages 6 and 12 months. Most features were extracted using the HBCD-MADE pipeline (Maryland Analysis of Developmental EEG, Debnath et al., 2020) and encompassed amplitude-related features of ERPs from a face perception experiment (Face), an auditory oddball experiment (MMN, termed after the mismatch negativity), and a visual evoked potential experiment (VEP). From a separate resting-state experiment (RS), the HBCD-MADE pipeline extracted power-spectral features. We extracted additional features from the RS experiment, namely microstates (Férat et al., 2022) and canonical time-series characteristics (catch22, Lubba et al., 2019).

The study at hand includes the following advances: First, we quantify the reliability, long-term stability, and discriminability of the different experiments and their associated features, each in the context of its respective experimental setup, in a large sample of over one thousand participants from the HBCD data set. Second, we extend the resting-state-derived features with microstates and canonical time-series characteristics and directly compare their reliability with that of the spectral features extracted natively by HBCD-MADE. Our results aim to inform future research on this and related data sets by guiding the selection of paradigms and features for predictive modeling and by providing reliability benchmarks to which observed effects can be related.

## Results

We analyzed longitudinal EEG data from the HBCD data set. Depending on the experiment, 948 to 1139 participants with a median age of 6.5 months were included in ses-V03, and 442 to 512 participants with a median age of 12.7 months were included in ses-V04 (Table S1). The median retest interval was 6.2 months (Figure S2). We divided participants into a discovery and a validation data set based on their recording sites (see Methods). All analyses were performed on the discovery data set unless stated otherwise. The held-out participants of the validation data set were used to cross-validate the selection of the most reliable features.

The data sets encompass three ERP experiments (Face, MMN, and VEP) and one RS experiment. The data were preprocessed using the HBCD-MADE pipeline (Debnath et al., 2020) accompanying the HBCD data set, which extracted specific features for each experiment. For the Face, MMN, and VEP experiments, mean amplitudes were extracted for all experimental conditions, several regions of interest (ROIs), and predefined time windows — idiosyncratic for each experiment (Figure S3, Figure S4). In addition to this standard extraction, the amplitudes of the difference waves were determined for the Face (face–control) and MMN (deviant–predeviant) experiments. For the VEP experiment, the adaptive mean amplitude (mean around the individual peak) and the peak latencies were additionally extracted using HBCD-MADE. The standardized measurement error (SME, Luck et al., 2021) was also extracted for all ERP experiments. For the RS experiment, HBCD-MADE extracted power-spectral features for each electrode in consecutive 1-Hz frequency bins (Figure S7A). To reduce the feature space, we averaged power within five predefined frequency bands (Table S2) and within the same ROIs that were predefined for the ERP experiments (Figure S7B).

Beyond the features natively extracted by HBCD-MADE, we computed further features from the RS data. As a first approach, we computed microstates (MS). Briefly, in microstate analysis, each data time point is assigned to one of several discrete states (here: five states, Figure S9A), based on its topography and the resulting sequence of states is then analyzed. As a first step, microstate parameters were calculated for each state, comprising global explained variance, mean correlation with the group state, mean duration, occurrence per second, and time coverage (Figure S9B) (Férat et al., 2022). Second, observed and expected transition matrices and their difference were computed (Figure S9C) (Férat et al., 2022). Third, information-theoretic features such as entropy, entropy rate, excess entropy, and partial autoinformation of the state sequences were computed (Figure S9D) (Férat et al., 2022). Together, these features formed three separate feature sets for which reliability was compared: *MS Parameters*, *MS Matrices*, and *MS Information*.

A final set of features was computed on the RS data using the catch22 library (Lubba et al., 2019). Catch22 is a reduced feature set from the highly comparative time-series analysis framework (hctsa, Fulcher et al., 2013), a large collection of features that can be extracted from any time-series irrespective of the data modality.

The catch22 subset was selected to comprise features with low redundancy (Lubba et al., 2019). Briefly, catch22 comprises distributional features, simple temporal statistics, (non-)linear autocorrelation, successive differences, fluctuation analysis, and others (Table 3). Mean and standard deviation were added as two simple additional features (sometimes termed catch24). All catch22 features were computed for the same ROIs as the power-spectral features (Figure S11).

## Reliability

First, for each feature we analyzed split-half reliability as a measure of internal consistency within each experimental run. For this, we divided each participant's experimental run into two halves. We then calculated intraclass correlation coefficients (ICCs), specifically the ICC(2,1) (Equation 2) with a Spearman-Brown correction (Equation 4), describing the absolute agreement between halves (Shrout & Fleiss, 1979). ICCs were verbally classified as *poor* ($<0.4$), *fair* ($\geq 0.4$, $<0.6$), *good* ($\geq 0.6$, $<0.75$), and *excellent* ($\geq 0.75$, Cicchetti, 1994). Second, we analyzed test-retest reliability of each feature between the full runs of ses-V03 and ses-V04 as a measure of long-term stability. For this, we calculated the ICC(3,1) (Equation 3) (Shrout & Fleiss, 1979), describing the consistency of features across sessions. We illustrate the distributions of ICCs per feature set in Figure 1 and Table 1. Detailed ICCs for the sub-features of each feature set, such as conditions, ROIs, or different metrics, are provided in the Supplementary Material. Due to the complex and partly hierarchical dependencies between experiments, data sets, features, and participants, all results are compared descriptively.

### *ERP amplitude-related features*

Figure 1A shows the distribution of reliabilities across all extracted features. Split-half reliabilities of ERP features were mostly distributed between the poor and good range, with VEP features scoring highest among all ERP experiments. Test-retest ICCs were considerably lower, with all ERP-derived features in the poor range (ICCs below 0.4).

Figure S5 and Figure S6 delineate split-half and test-retest reliabilities for the different experimental conditions, components, and ROIs. Reliabilities of visual or auditory responses were generally higher than those of the difference waves (i.e., face–control, deviant–predeviant). Apart from single exceptions, no systematic difference in split-half reliabilities between 6-month-olds and 12-month-olds was observed. Within the MMN experiment, features of conditions with more trials showed higher reliabilities than features of conditions with fewer trials. The same applied to test-retest reliabilities (Figure S6).

The SME, as a measure of data quality, showed good (Face) to excellent (MMN and VEP) split-half reliabilities (Figure S5). Due to its dependence on the number of trials, the SME was only used for split-half reliability estimation.

We further performed a feature selection within each feature set (see Methods). For this, we calculated a score based on the weighted ranks of split-half and test-retest reliabilities (Equation 5), selected (up to) the highest 8 scoring features per set, and evaluated their ICCs on the independent validation data set. Comparing these cross-validated ICCs among the ERP experiments, VEP features showed the lowest split-half but the highest test-retest reliabilities, whereas the highest-scoring MMN features slightly outperformed their counterparts from the Face experiment (Figure 1B).

The most reliable features of the Face experiment were derived from the P400 component of the face and control conditions in occipital and bilateral parietal ROIs (Table 2a). The most reliable features of the MMN experiment were derived from the standard condition in both time windows of the mismatch response (MMR1 and MMR2), mostly at frontal and temporal ROIs (Table 2b). VEP features were only analyzed at the oz ROI, where the adaptive mean amplitudes of all three time windows were most reliable (Table 2c).

Table 1: Descriptive summary of ICCs. For each feature set, quantiles of split-half and test-retest reliabilities are illustrated. Split-half rows further report the percentage of features exceeding ICC thresholds of 0.4 (fair), 0.6 (good), and 0.75 (excellent reliability); test-retest rows use the lower thresholds 0.2, 0.3, and 0.4 (fair reliability, Cicchetti, 1994). In addition, the top 1 and mean top 5 ICCs (averaged in Fisher-z space and back-transformed) and the number of features are reported for each set. The largest value per row is indicated in bold.

| Metric | Face | MMN | VEP | Spectral | MS Parameters | MS Matrices | MS Information | catch22 |
| --- | --- | --- | --- | --- | --- | --- | --- | --- |
| **Split-half (ses-V03)** | | | | | | | | |
| N features | 21 | 28 | 9 | 35 | 25 | 60 | 8 | **168** |
| Q25 | 0.20 | 0.29 | 0.54 | **0.92** | 0.79 | 0.28 | 0.87 | 0.30 |
| Median | 0.50 | 0.49 | 0.61 | **0.96** | 0.85 | 0.71 | 0.89 | 0.66 |
| Q75 | 0.52 | 0.57 | 0.65 | **0.97** | 0.88 | 0.83 | 0.95 | 0.85 |
| Q90 | 0.59 | 0.74 | 0.72 | 0.97 | 0.94 | 0.86 | **0.97** | 0.91 |
| % ICC>0.40 | 67% | 64% | **100%** | **100%** | **100%** | 67% | **100%** | 70% |
| % ICC>0.60 | 10% | 18% | 56% | **100%** | **100%** | 67% | **100%** | 55% |
| % ICC>0.75 | 0% | 11% | 0% | **100%** | 92% | 40% | **100%** | 41% |
| Top 1 | 0.63 | 0.80 | 0.74 | 0.97 | 0.95 | 0.88 | **0.99** | 0.99 |
| Top 5 (mean) | 0.59 | 0.76 | 0.67 | 0.97 | 0.93 | 0.87 | 0.96 | **0.99** |
| **Split-half (ses-V04)** | | | | | | | | |
| N features | 21 | 32 | 9 | 35 | 25 | 60 | 8 | **168** |
| Q25 | 0.19 | 0.34 | 0.47 | **0.94** | 0.78 | 0.25 | 0.92 | 0.32 |
| Median | 0.52 | 0.48 | 0.55 | **0.96** | 0.81 | 0.76 | 0.94 | 0.72 |
| Q75 | 0.59 | 0.58 | 0.60 | **0.97** | 0.87 | 0.82 | 0.96 | 0.85 |
| Q90 | 0.61 | 0.66 | 0.61 | 0.97 | 0.91 | 0.89 | **0.97** | 0.91 |
| % ICC>0.40 | 67% | 66% | **100%** | **100%** | **100%** | 67% | **100%** | 68% |
| % ICC>0.60 | 19% | 19% | 33% | **100%** | **100%** | 67% | **100%** | 55% |
| % ICC>0.75 | 0% | 3% | 0% | **100%** | 88% | 52% | **100%** | 43% |
| Top 1 | 0.67 | 0.78 | 0.62 | 0.98 | 0.93 | 0.93 | 0.99 | **0.99** |
| Top 5 (mean) | 0.63 | 0.71 | 0.59 | 0.97 | 0.92 | 0.92 | 0.97 | **0.99** |
| **Test-retest** | | | | | | | | |
| N features | 21 | 28 | 9 | 35 | 25 | 60 | 8 | **168** |
| Q25 | 0.14 | 0.10 | 0.21 | **0.32** | 0.14 | 0.04 | 0.11 | 0.03 |
| Median | 0.25 | 0.15 | 0.22 | **0.42** | 0.21 | 0.13 | 0.20 | 0.10 |
| Q75 | 0.29 | 0.27 | 0.24 | **0.45** | 0.25 | 0.18 | 0.25 | 0.21 |
| Q90 | 0.32 | 0.32 | 0.29 | **0.47** | 0.39 | 0.20 | 0.30 | 0.30 |
| % ICC>0.20 | 57% | 39% | 78% | **97%** | 52% | 13% | 50% | 28% |
| % ICC>0.30 | 24% | 14% | 11% | **77%** | 24% | 0% | 12% | 10% |
| % ICC>0.40 | 0% | 0% | 0% | **54%** | 12% | 0% | 0% | 0% |
| Top 1 | 0.36 | 0.38 | 0.33 | **0.53** | 0.44 | 0.24 | 0.37 | 0.38 |
| Top 5 (mean) | 0.33 | 0.34 | 0.26 | **0.49** | 0.39 | 0.24 | 0.26 | 0.37 |

### *RS power-spectral features*

Next, power-spectral features derived from the RS experiment reached split-half ICCs in the excellent range and test-retest reliabilities ranging from poor to fair, substantially outperforming all ERP-derived features and the other RS-derived features (Figure 1A). The same pattern persisted after feature selection (Figure 1B). The most reliable features identified by cross-validation were derived from higher frequency bands, such as the alpha, beta, and gamma bands, and from frontal and temporal ROIs (Table 2d). A more granular analysis revealed comparatively high split-half reliabilities above 6 Hz and a peak in test-retest reliability around 7 Hz (Figure S8), both corresponding to the infant alpha band (Table S2).

When comparing distributional aspects of the test-retest ICCs between feature sets, spectral features scored highest (Table 1). Spectral features were only outperformed

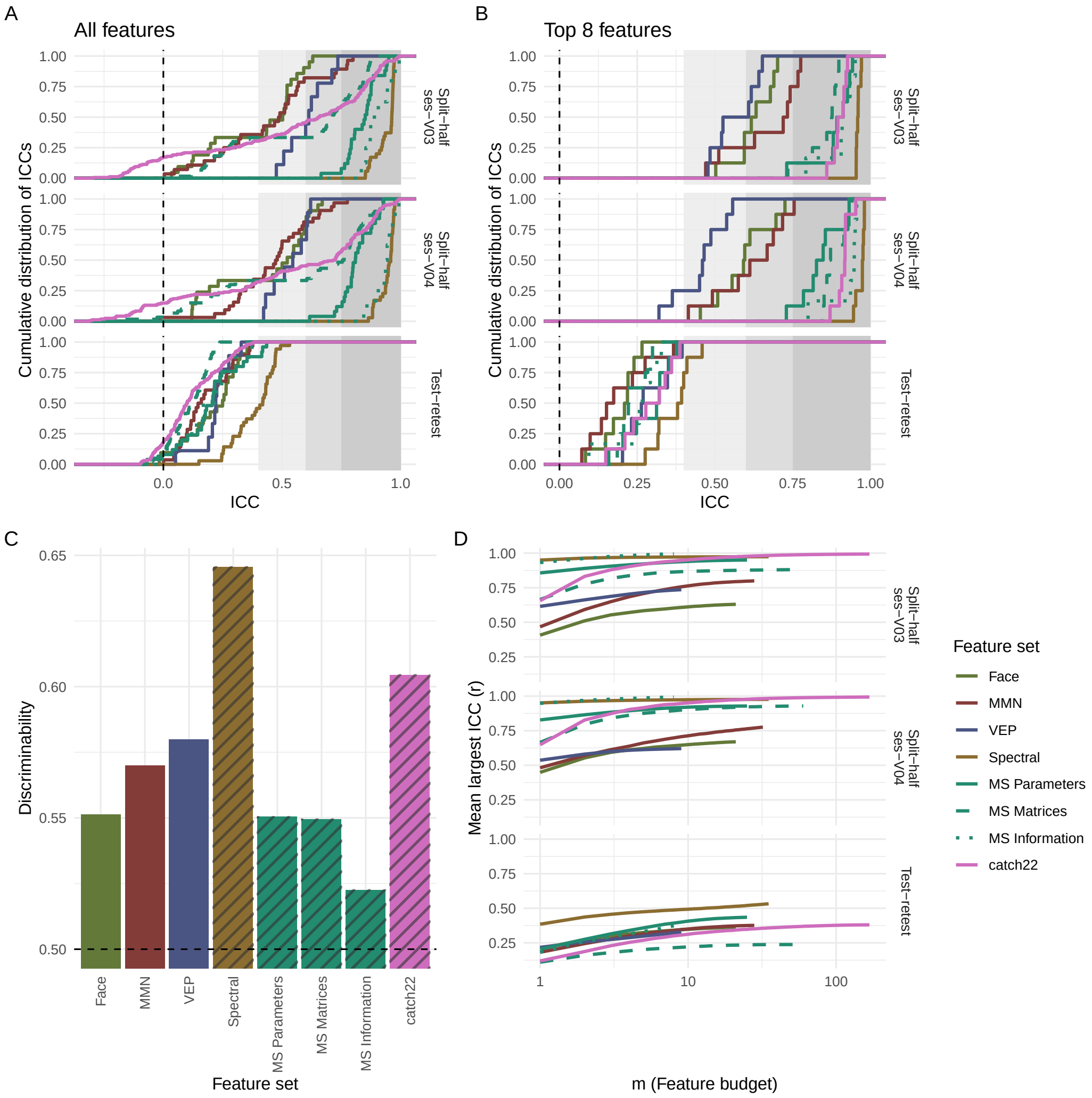

Figure 1: Reliability comparison between feature sets. A&B: Split-half reliability (upper two panels) and test-retest reliability (lower panel) of features from the different feature sets (color-coded). The x axes illustrate the ICC, whereas the y axes depict its cumulative distribution. Shaded gray areas indicate the ranges of fair (light gray), good, and excellent reliability (dark gray). A: Raw ICC estimates across all features of each set, computed on the discovery data set. B: The 8 best-performing features per set, selected on the discovery data set and evaluated on the validation data set. C: Discriminability (y axis) for each feature set (x axis). Colors separate analysis approaches, consistent with the color coding in the remaining manuscript. Patterns indicate whether features were derived from resting-state (stripes) or task-based data (no stripes). D: Best-of-m curves. For each feature set and feature budget $m$ (x axis), $m$ features were repeatedly sampled, and the highest ICC was averaged across iterations (y axis). ICCs can only be compared between feature sets at the same $m$.

Table 2: Features selected per feature set by consensus voting on the discovery data set. V03 and V04: within-session split-half ICCs; Retest: across-session test-retest ICC. Score: weighted Borda score of the ICC ranks (Equation 5), in descending order.

(a) Face

| Measure | Component | ROI | Condition | V03 | V04 | Retest | Score |
|---|---|---|---|---|---|---|---|
| MeanAmp | P400 | p8 | control | 0.62 | 0.67 | 0.30 | 0.84 |
| MeanAmp | P400 | oz | control | 0.52 | 0.55 | 0.36 | 0.73 |
| MeanAmp | P400 | p7 | control | 0.63 | 0.65 | 0.26 | 0.73 |
| MeanAmp | P400 | p8 | face | 0.50 | 0.58 | 0.35 | 0.68 |
| MeanAmp | P400 | oz | face | 0.52 | 0.52 | 0.32 | 0.61 |
| MeanAmp | N290 | p8 | face | 0.52 | 0.61 | 0.26 | 0.59 |
| MeanAmp | P400 | p7 | face | 0.51 | 0.60 | 0.27 | 0.57 |
| MeanAmp | NC | fcz | control | 0.45 | 0.57 | 0.29 | 0.50 |

(b) MMN

| Measure | Component | ROI | Condition | V03 | V04 | Retest | Score |
|---|---|---|---|---|---|---|---|
| MeanAmp | MMR1 | f7f8 | standard | 0.80 | 0.72 | 0.38 | 1.00 |
| MeanAmp | MMR1 | f3f4 | standard | 0.78 | 0.71 | 0.36 | 0.89 |
| MeanAmp | MMR2 | f3f4 | standard | 0.73 | 0.66 | 0.29 | 0.75 |
| MeanAmp | MMR2 | t7t8 | standard | 0.72 | 0.66 | 0.27 | 0.64 |
| MeanAmp | MMR1 | fcz | standard | 0.59 | 0.63 | 0.28 | 0.62 |
| MeanAmp | MMR1 | f3f4 | deviant | 0.49 | 0.53 | 0.36 | 0.61 |
| MeanAmp | MMR2 | f3f4 | deviant | 0.53 | 0.59 | 0.29 | 0.59 |
| MeanAmp | MMR2 | f7f8 | standard | 0.77 | 0.58 | 0.26 | 0.57 |

(c) VEP

| Measure | Component | ROI | Condition | V03 | V04 | Retest | Score |
|---|---|---|---|---|---|---|---|
| AdaptiveMean | N1 | oz | vep | 0.61 | 0.61 | 0.28 | 0.81 |
| AdaptiveMean | P1 | oz | vep | 0.71 | 0.58 | 0.23 | 0.72 |
| AdaptiveMean | N2 | oz | vep | 0.62 | 0.62 | 0.22 | 0.62 |
| Latency | N1 | oz | vep | 0.51 | 0.47 | 0.33 | 0.62 |
| MeanAmp | P1 | oz | vep | 0.60 | 0.51 | 0.24 | 0.59 |
| MeanAmp | N1 | oz | vep | 0.48 | 0.55 | 0.22 | 0.41 |
| MeanAmp | N2 | oz | vep | 0.54 | 0.60 | 0.21 | 0.41 |
| Latency | P1 | oz | vep | 0.65 | 0.42 | 0.19 | 0.31 |

(d) Spectral

| ROI | Band | V03 | V04 | Retest | Score |
|---|---|---|---|---|---|
| t7t8 | Alpha | 0.97 | 0.98 | 0.47 | 0.94 |
| f3f4 | Beta | 0.97 | 0.98 | 0.47 | 0.93 |
| fcz | Beta | 0.97 | 0.98 | 0.46 | 0.89 |
| f7f8 | Beta | 0.97 | 0.97 | 0.47 | 0.88 |
| f7f8 | Gamma | 0.97 | 0.97 | 0.47 | 0.87 |
| t7t8 | Gamma | 0.97 | 0.96 | 0.53 | 0.83 |
| fcz | Alpha | 0.97 | 0.97 | 0.47 | 0.82 |
| t7t8 | Beta | 0.96 | 0.97 | 0.49 | 0.81 |

(e) MS Parameters

| Measure | State | V03 | V04 | Retest | Score |
|---|---|---|---|---|---|
| mean_corr | A | 0.94 | 0.83 | 0.44 | 0.91 |
| mean_corr | C | 0.95 | 0.84 | 0.41 | 0.89 |
| mean_corr | F | 0.93 | 0.88 | 0.34 | 0.82 |
| occurrences | F | 0.88 | 0.93 | 0.31 | 0.80 |
| mean_corr | B | 0.94 | 0.73 | 0.42 | 0.74 |
| mean_corr | D | 0.79 | 0.89 | 0.35 | 0.68 |
| timecov | F | 0.84 | 0.91 | 0.22 | 0.57 |
| gev | C | 0.89 | 0.80 | 0.21 | 0.53 |

(f) MS Matrices

| Type | Source | Target | V03 | V04 | Retest | Score |
|---|---|---|---|---|---|---|
| expected | D | F | 0.86 | 0.93 | 0.24 | 0.89 |
| expected | A | B | 0.88 | 0.80 | 0.21 | 0.80 |
| expected | C | F | 0.83 | 0.89 | 0.24 | 0.80 |
| expected | B | F | 0.84 | 0.92 | 0.20 | 0.79 |
| expected | B | A | 0.87 | 0.83 | 0.20 | 0.77 |
| observed | D | F | 0.76 | 0.82 | 0.24 | 0.74 |
| observed | C | F | 0.76 | 0.82 | 0.24 | 0.73 |
| expected | C | A | 0.87 | 0.84 | 0.18 | 0.70 |

(g) MS Information

| Measure | Parameter | V03 | V04 | Retest | Score |
|---|---|---|---|---|---|
| Entropy rate | history=4 | 0.91 | 0.94 | 0.25 | 0.75 |
| Entropy | – | 0.87 | 0.93 | 0.27 | 0.67 |
| Partial autoinfo. | lag=2 | 0.85 | 0.84 | 0.37 | 0.62 |
| Excess entropy | history=4 | 0.94 | 0.95 | 0.14 | 0.58 |
| Excess entropy | history=12 | 0.87 | 0.94 | 0.17 | 0.50 |
| Partial autoinfo. | lag=1 | 0.83 | 0.89 | 0.22 | 0.38 |

(h) catch22

| Feature | ROI | V03 | V04 | Retest | Score |
|---|---|---|---|---|---|
| entropy_pairs | f3f4 | 0.93 | 0.92 | 0.38 | 0.97 |
| entropy_pairs | t7t8 | 0.94 | 0.92 | 0.34 | 0.94 |
| SD | fcz | 0.94 | 0.94 | 0.32 | 0.93 |
| forecast_error | f3f4 | 0.93 | 0.92 | 0.33 | 0.91 |
| SD | t7t8 | 0.89 | 0.93 | 0.37 | 0.91 |
| entropy_pairs | p8 | 0.91 | 0.90 | 0.35 | 0.91 |
| entropy_pairs | fcz | 0.91 | 0.89 | 0.38 | 0.90 |
| entropy_pairs | oz | 0.90 | 0.90 | 0.35 | 0.89 |

by microstate or catch22 features in some distributional aspects of their split-half reliabilities (Table 1).

### *Microstates*

The three microstate feature sets (MS Parameters, MS Matrices, and MS Information) showed split-half reliabilities up to the excellent range but poor test-retest reliabilities (Figure 1A). After feature selection, all microstate feature sets showed excellent split-half reliabilities, outperforming all ERP-derived features, but poor test-retest reliabilities on par with ERP-derived features (Figure 1B). Mean correlation with the group state was the feature with the highest test-retest reliabilities (reaching the fair range, Figure S10A&D, Table 2). Within the MS Matrices feature set, reliabilities were substantially higher for observed and expected transition probabilities than for their differences (Figure S10B&E), whereas reliabilities of expected probabilities were slightly higher than those of observed probabilities (Figure S10B, Table 2). Among the information-theoretic features, partial autoinformation at lag 2 showed the highest test-retest reliability, followed by entropy and the entropy rate at a history length of 4 (Figure S10C&F, Table 2). Information-theoretic features reached higher split-half reliabilities than the other two microstate feature sets, whereas their test-retest reliabilities were comparable to those of miscrostate parameters (Figure 1A&B), and their discriminability was lowest among all feature sets (Figure 1C). Microstates performed better than ERP-derived features in split-half reliabilities, while performing on par regarding test-retest reliabilities (Figure 1A&B). However, spectral features derived from the same RS experiment outperformed microstates in all comparisons.

### *catch22*

The catch22 features derived from the RS experiment showed a wide range of split-half ICCs from poor to excellent and test-retest ICCs in the poor range (Figure 1A). After feature selection, catch22 features still performed worse than spectral features but better than most other feature sets (Figure 1B). `entropy_pairs` (Shannon entropy of two successive letters in an equiprobable 3-letter symbolization), `forecast_error` (mean error of a rolling 3-sample mean forecast), and the standard deviation of the time series (`SD`) were selected as most reliable in the cross-validation approach (Table 3, Table 2). Furthermore, `whiten_timescale`, `stretch_decreasing`, `high_fluctuation`, `acf_timescale`, and `centroid_freq` (Table 3) performed comparably well in test-retest reliability across different ROIs (Figure S12).

## Discriminability

Next, we compared the feature sets by means of their discriminability (Bridgeford et al., 2021), a nonparametric reliability measure that quantifies how consistently repeated measurements of the same participant are more similar to one another than to measurements from different participants (Equation 6). Discriminability was calculated using Euclidean distances on the z-score normalized data of each feature set, with each set encompassing a different number of features, and ranges from 0.5 (chance level) to 1 (perfect discriminability). Figure 1C illustrates the discriminability of each feature set. Spectral features from the RS experiment were the most discriminable, followed by catch22 features, ERP-derived amplitude features, and lastly microstate features.

## Best-of-m curves

We calculated best-of-$m$ curves, which allow comparing the reliabilities of feature sets despite their different sizes (see Methods). This provides a different perspective than a plain comparison of the ICC distributions between feature sets (Figure 1A), which are strongly influenced by the number of features. A high proportion of unreliable features can left-skew or left-shift a distribution despite a high number of reliable features. Best-of-$m$ curves partially mitigate this limitation by drawing a feature budget and picking the top-performing feature.

Briefly, over thousands of iterations, we sampled different feature budgets $m$ (i.e., the number of features compared per feature set). The highest ICC within each sample was averaged across iterations for that budget. Feature sets can only be compared at the same budget $m$.

Figure 1D illustrates the best ICC magnitudes when sampling $m$ random features from each set. Spectral features provided the highest test-retest ICCs and, together with the microstate-derived information-theoretic features, the highest split-half ICCs. These results again confirm the superiority of spectral features from the RS experiment over other RS-derived features and amplitude-related features from the ERP experiments.

## Discussion

The present study analyzed the split-half reliability, long-term stability (from 6 to 12 months of age), and discriminability of EEG features derived from the developmental HBCD data set. First, we analyzed the features extracted by the HBCD-MADE pipeline, demonstrating that spectral features from the RS experiment vastly outperform amplitude-related features from the ERP experiments (Figure 1). As the RS-derived features were most reliable, we further extracted microstate and catch22 features from the RS experiment, both of which showed lower reliability than pure spectral power features.

Among all ERPs, VEP features showed the highest reliabilities after cross-validation (Figure 1B), despite the short experimental time of only one minute (Figure S1). Amplitudes of early visual and auditory components were generally most reliable (Figure S5, Figure S6). The difference waves (face–control and deviant–predeviant) showed considerably lower reliability, consistent with previous findings (Haartsen et al., 2021). The reliability of two constituent features is usually higher than the reliability of their difference score as soon as the features are correlated (Hajcak et al., 2017), which is plausible in the current context, as both constituent features derive from similar conditions (i.e., two visual or two auditory responses). This result is particularly relevant, as many of the most common ERP features used to predict neurodevelopmental outcomes derive from difference waves (Banaschewski & Brandeis, 2007).

Among the spectral features, features from the theta, alpha, beta, and gamma bands showed comparably high reliabilities, with ICCs peaking in the infant alpha band (Figure S8). This is in line with previous research in adults reporting higher reliabilities in the (adult) theta, alpha, and beta bands (Gudmundsson et al., 2007), also peaking in the alpha band (Gasser et al., 1985). Note, however, that we compared different features derived from different experiments, as provided by the HBCD preprocessing. Spectral features extracted from the ERP data sets could yield comparable reliabilities.

Information-theoretic features derived from the RS experiment also reached relatively high split-half reliabilities compared to other features (Table 2g&h). The high-scoring `entropy_pairs` feature of the catch22 set corresponds to the Shannon entropy of two successive letters in an equiprobable 3-letter symbolization (Table 3), calculated on the time series of a single ROI, whereas the entropy of microstates is based on discrete states (letters) derived from whole-brain topographies. Despite these different levels of abstraction, entropy and information-theoretic measures in general seem to be relatively reliable compared to the other tested features (Gudmundsson et al., 2007).

Across all feature sets, measures closely related to data quality showed higher reliabilities. For instance, the SME (Luck et al., 2021) — a measure of data quality — showed the highest split-half reliabilities within all three ERP experiments (Figure S5). Within MS Parameters, the mean spatial correlation with the group state (`mean_corr`) showed the largest split-half and test-retest reliabilities (Table 2e). Analogously, in the catch22 set, the simple standard deviation of an ROI's signal, which is closely related to signal quality, was relatively reliable (Table 2h). Signal quality is also directly related to spectral power, e.g., via motion artifacts (Kaiser et al., 2021; Kappenman & Luck, 2010). The same applies to entropy-related measures, as noise can render an EEG time series more complex by adding uncertainty. This relates to all computed information-theoretic measures to varying degrees. It is therefore reasonable to assume that both reliability and discriminability increase if a participant provides data of similar quality across two sessions which, at the same time, differs from the data quality of other participants (Figure 1). Although thorough preprocessing including several artifact correction steps was conducted, the association between reliability and features closely affected by data quality persisted throughout all feature sets.

With the exception of some power-spectral features, test-retest ICCs were in the poor range according to common reliability benchmarks (Cicchetti, 1994; Koo & Li, 2016). This is not surprising, as the experiments are much shorter than in comparable adult studies. However, we observed no general pattern of increased reliability at 12 months compared to 6 months. Further, during the 6-month retest interval of the current study, the participants' life experience doubled, and their brains and bodies grew substantially, which is not comparable to changes in adult participants within a similar retest interval. Despite this large relative retest interval, it is remarkable that many electrophysiological markers expressed reliabilities greater than zero. This suggests that at least some stable traits can be disentangled from the infant EEG, which may become predictive of later (neuro)developmental outcomes.

The current study does not aim at benchmarking the interpretability or predictive power of the features which were analyzed for reliability. Reliability does not automatically imply predictive power. However, it defines a ceiling for a feature's predictive potential.

## Methods

### Data set

We used the Healthy Brain and Child Development (HBCD) data set (release 2.0.1, April 23, 2026) (Consortium, 2026; Volkow et al., 2024). The HBCD data set derives from a large-scale, longitudinal, multi-site study of brain development from birth to age 3, with the current release including children up to age 2. It comprises a wide range of data types, including neuroimaging, behavioral, and environmental data. For this study, we focused on the electroencephalography (EEG) data (Fox et al., 2024). The data had already been preprocessed using the HBCD-MADE pipeline (Maryland Analysis of Developmental EEG, Debnath et al., 2020). We included all participants with available EEG data after preprocessing and quality control. Preprocessing included filtering, bad channel identification and removal, independent component analysis, interpolation, and re-referencing. At the time of analysis, sessions ses-V03 and ses-V04 were available, comprising infant EEG sessions at the ages of 3–9 and 9–15 months, respectively. Additionally, 3 participants were excluded from the analysis due to either a negative age difference between sessions (ses-V04 − ses-V03) or inconsistent recording site information.

## Data partitioning

We partitioned the data into a discovery and a validation data set. For this, all participants of 8 sites (hbcdsite70, hbcdsite72, hbcdsite77, hbcdsite78, hbcdsite79, hbcdsite84, hbcdsite93, and hbcdsite95) were assigned to the validation data set, whereas participants from the remaining 20 sites formed the discovery data set. All primary analyses were performed on the larger discovery data set. The validation data set was used to evaluate the reliability of the features selected on the discovery data set. However, the following processing steps were performed on participants of both partitions unless stated otherwise.

## EEG preprocessing and feature extraction

All three event-related potential (ERP) experiments — face perception (Face), auditory oddball (MMN), and visual evoked potential (VEP) — and the video resting-state experiment (RS) were preprocessed, and features were extracted using the HBCD-MADE pipeline (Debnath et al., 2020). For each ERP experiment, the HBCD-MADE pipeline automatically extracted ERP features, encompassing mean amplitudes and the standardized measurement error (SME, Luck et al., 2021). For the VEP experiment, adaptive mean amplitudes and peak latencies were additionally extracted. All measures were derived from predefined regions of interest (ROIs) and time windows based on previous literature, as implemented in the HBCD-MADE pipeline. These time windows were partly age-dependent. For the RS experiment, power spectra were extracted for all electrodes in frequency bins of 1 Hz. For the full experimental sessions, all values had already been extracted and were available from the online database. We then split each session into two halves and re-ran the feature extraction steps of the HBCD-MADE pipeline for each half. This resulted in three sets of electrophysiological features (first half, second half, and entire session) for each session (ses-V03 and ses-V04), which entered the reliability analyses. Following the recommendations of the HBCD documentation[1], we only included a participant's experiment if a minimum number of epochs was retained. Cutoffs were set at 36 epochs for the VEP experiment, 30 epochs per condition for the MMN experiment, and 15 epochs per condition for the Face experiment. For the RS experiment, we set a cutoff of 108 seconds of data.

## ERP condition selection

We mainly focused on the ERPs at ROIs, which were automatically extracted by the HBCD-MADE pipeline and are therefore readily available in the data tables of the HBCD data set. The extracted ERP attributes were either investigated directly or used to compute differences (i.e., Face experiment: face–control; MMN experiment: deviant–predeviant[2]). Each ROI comprised the average of a set of neighboring electrodes within the dense electrode grid; e.g., the oz ROI comprises the average of electrodes O1, Oz, and O2, and analogously for the other ROIs[3].

The Face experiment consisted of two blocks. In the first block, 50 upright and 50 inverted (upside-down) faces were presented on the screen for 500 ms each, with a jittered inter-stimulus interval (ISI) of 600–700 ms. In the second block, inverted faces were replaced by objects. We focused on the N290, P400, and NC (negative central) components, either using the extracted features of the face (upright face) or control conditions (objects, inverted faces) or contrasting face vs. control conditions (Figure S3). Because each participant's experiment was already divided into two blocks, we treated these two blocks as the within-session split for split-half reliability estimation instead of further subdividing the experimental session. For this reason, the split-half reliability of the control condition (and of the difference) compares inverted faces to objects. To obtain hypothetical feature values for the entire experiment, we averaged the amplitudes across both blocks.

[1] https://docs.hbcdstudy.org/latest/instruments/eeg/

[2] Due to an artifact in the data, it is currently recommended to use predeviant rather than standard trials. See https://docs.hbcdstudy.org/latest/instruments/eeg/qc/#stimtracker-artifact-detection.

[3] https://docs-hbcd-made.readthedocs.io/en/latest/derivatives_ERPspecs/

In the auditory oddball experiment (termed MMN after the adult mismatch negativity), participants were presented with 569 frequent (“ba”) and 98 deviant (“da”) syllables. Stimuli lasted 200 ms with an ISI of 820 ms (ses-V03) or 600 ms (ses-V04). We focused on the mismatch response (MMR) and its subdivisions MMR1 and MMR2 (Figure S3). Following the advice of the HBCD-MADE documentation, we contrasted deviant vs. predeviant stimuli for the MMR. Features were extracted for the full session as well as for the first and second half of the session, which we treated as the within-session split for split-half reliability estimation.

In the VEP experiment, a checkerboard reversing in colors at 2 Hz was presented on the screen for a total of 120 reversals. We focused on the early visual components N1, P1, and N2 at the oz ROI (Figure S3). Features were extracted for the full session as well as for the first and second half of the session.

### Microstate processing

We closely followed the approach of the pycrostates toolbox for microstate (MS) analysis (Férat et al., 2022). First, we concatenated the RS epochs from the HBCD-MADE pipeline. The continuous data were then bandpass filtered between 1 and 20 Hz using a zero-phase, non-causal finite impulse response filter (MNE-Python defaults: Hamming-windowed sinc, 0.0194 passband ripple, 53 dB stopband attenuation) with an automatically selected filter length (approx. 3.3 s), a 1-Hz lower transition band ($-6$ dB cutoff $\approx 0.5$ Hz), and a 5-Hz upper transition band ($-6$ dB cutoff $\approx 22.5$ Hz). The data were transformed back into pseudo-epochs and decimated to 250 Hz.

Next, the global field power, a measure of the overall strength of the electric field, was computed for each participant, and its peaks were extracted as time points of high signal-to-noise ratio (minimum peak distance of 3 samples). Then, for each participant, session, and split (first and second half of each session), a modified k-means clustering algorithm (Pascual-Marqui et al., 1995) was applied with a predefined number of five clusters. The resulting cluster centroids served as input for a group-level clustering, again with five clusters. This was performed separately for each session and split. Group clusters were only estimated on the discovery data set and were applied to both the discovery and validation data sets (see above). The resulting group clusters were polarity-invariant, visualized, and automatically reordered to match the common naming convention of microstates (Figure S9A) (Michel & Koenig, 2018). To enable this automatic reordering of each group clustering result, a cluster template was estimated once using all data (discovery and validation, ses-V03 and ses-V04, no splits) to maximize the stability of the template. This template was visually inspected and manually reordered to match the aforementioned naming convention. The clusters of each group clustering were then matched against this template by maximizing their spatial correlation using the Hungarian algorithm (Férat et al., 2022). Note that information leakage between data sets is unlikely here, as the template estimated on all data only affects the cluster names, not the group clustering used for further analyses. Backfitting was conducted using a segmentation-smoothing algorithm (Pascual-Marqui et al., 1995), assigning one microstate label to each time point of the individual preprocessed data (label smoothing factor 10, half window size 10, minimum segment length of 5 samples, rejection of edges).

## catch22 processing

We further computed features from the highly comparative time-series analysis framework (hctsa, Fulcher & Jones, 2017), a diverse set of methods to extract features from any time-series data. In particular, we extracted the canonical time-series characteristics (catch22), a subset of features that aims to provide strong classification performance on a set of benchmark tasks (unrelated to EEG) with low redundancy among features (Lubba et al., 2019), using the pycatch22 library in Python (v. 0.4.5). To reduce the feature space, we extracted one set of features for each of the ROIs predefined for the spectral features, averaging the time series of all channels within an ROI.

## Investigated features

### *ERP features*

Mean amplitudes were extracted for all ERPs within predefined time windows by averaging the signal at the respective ROI over the entire window in which the peak was expected (Figure S3). For the VEP experiment, peak latencies and adaptive mean amplitudes were additionally extracted from the grand mean. For this, a time window of $\pm 10$ ms around the peak latency was defined, and the signal within it was averaged to obtain the adaptive mean amplitude. In addition, the SME was calculated (Luck et al., 2021). In the HBCD-MADE pipeline, the SME is calculated as the standard deviation of the single-trial amplitudes divided by the square root of the number of trials. Because the SME depends on the number of trials, its reliability was only assessed using the split-half approach, not across sessions (see below).

### *Spectral features*

Resting-state power was calculated as Welch's power spectral density for each electrode and 1-Hz frequency bin from 1 to 50 Hz using $\log(1+x)$-transformed power (Equation 1). All computations were performed per participant, session, and split. For some analyses, frequencies were grouped into frequency bands tailored to infants (Table S2) (Georgieva et al., 2020). For other analyses, power was averaged across electrodes for each frequency. Group results for raw data visualization likewise show the mean.

$$\text{Log Power} = \log_{10}(1 + (\mu V^2/Hz)) \tag{1}$$

### *Microstate features*

#### *General microstate parameters*

Several parameters were extracted for each participant, session, and split. The global explained variance of a microstate is the sum of the variance explained at the time points assigned to that microstate. The mean correlation of a state is the mean correlation of each time point with its assigned state. Time coverage indicates the proportion of time points assigned to a state. Mean duration is the mean duration of each state, and occurrence is the mean number of occurrences of each state per second.

#### *Transition matrices*

Observed transition matrices were computed for each participant, session, and split by counting the observed transitions between states and converting them to probabilities. Next, expected transition matrices were computed as the theoretical transition probabilities based on the time coverage of each microstate, neglecting the actual order. Additionally, difference matrices between observed and expected matrices were computed, illustrating deviations of the observed from the theoretical transitions.

#### *Information-theoretic features*

We further extracted information-theoretic features from the microstate sequences. For entropy, entropy rate, and excess entropy, consecutive repetitions of the same microstate were ignored (i.e., a sequence AAACCDCC was collapsed to ACDC). First, Shannon entropy was calculated as a measure of disorder (Shannon, 1948). Next, the entropy rate as a measure of Kolmogorov complexity (i.e., randomness) was computed with history lengths 4 and 8 (Von Wegner et al., 2024). Then, excess entropy as a measure of statistical complexity was obtained for history lengths of 4, 8, and 12 (Von Wegner et al., 2024). Whereas the entropy rate increases with randomness, the excess entropy peaks at intermediate levels of randomness, where a statistical model of the data is most sophisticated (Von Wegner et al., 2024). Lastly, the partial autoinformation was computed on the full sequence including repetitions, describing the dependence between two microstates at a given lag (lags 1 to 2) while neglecting intermediate states, with low values at lag 2 pointing towards a Markovian process (Von Wegner et al., 2024).

### ***catch22 (hctsa) features***

We extracted 24 features (the 22 catch22 features plus mean and standard deviation), loosely divided into several categories, including distributional features, simple temporal statistics, (non-)linear autocorrelation, successive differences, fluctuation analysis, and others (Table 3). In general, most catch22 and hctsa features strongly depend on EEG preprocessing. We used the data preprocessed for the microstate analyses; optimizing the preprocessing of these features with regard to reliability is beyond the scope of this study. We applied an outlier-robust sigmoid transformation (Fulcher et al., 2013) independently to each feature, with the normalization parameters estimated on the discovery data set and applied to both the discovery and validation data sets.

Table 3: The catch22/catch24 feature set (Lubba et al., 2019).

| Feature name | Category | Description |
| --- | --- | --- |
| `mode_5` | Distribution | Mode of z-scored distribution (5-bin histogram) |
| `mode_10` | Distribution | Mode of z-scored distribution (10-bin histogram) |
| `stretch_high` | Simple temporal statistics | Longest period of consecutive values above the mean |
| `outlier_timing_pos` | Simple temporal statistics | Time intervals between successive extreme events above the mean |
| `outlier_timing_neg` | Simple temporal statistics | Time intervals between successive extreme events below the mean |
| `acf_timescale` | Linear autocorrelation | First 1/e crossing of autocorrelation function |
| `acf_first_min` | Linear autocorrelation | First minimum of autocorrelation function |
| `low_freq_power` | Linear autocorrelation | Total power in lowest fifth of frequencies in the Fourier power spectrum |
| `centroid_freq` | Linear autocorrelation | Centroid of the Fourier power spectrum |
| `forecast_error` | Linear autocorrelation | Mean error from a rolling 3-sample mean forecasting |
| `trev` | Nonlinear autocorrelation | Time-reversibility statistic, mean of (x_t+1 - x_t)^3 |
| `ami2` | Nonlinear autocorrelation | Automutual information, m = 2, tau = 5 |
| `ami_timescale` | Nonlinear autocorrelation | First minimum of the automutual information function |
| `high_fluctuation` | Successive differences | Proportion of successive differences exceeding 0.04 SD (Mietus 2002) |
| `stretch_decreasing` | Successive differences | Longest period of successive incremental decreases |
| `entropy_pairs` | Successive differences | Shannon entropy of two successive letters in equiprobable 3-letter symbolization |
| `whiten_timescale` | Successive differences | Change in correlation length after iterative differencing |
| `embedding_dist` | Successive differences | Exponential fit to successive distances in 2-d embedding space |
| `dfa` | Fluctuation analysis | Proportion of slower timescale fluctuations that scale with DFA (50% sampling) |
| `rs_range` | Fluctuation analysis | Proportion of slower timescale fluctuations that scale with linearly rescaled range fits |
| `transition_matrix` | Others | Trace of covariance of transition matrix between symbols in 3-letter alphabet |
| `periodicity` | Others | Periodicity measure of Wang et al. (2007) |
| `mean` | Distribution moments | Mean |
| `SD` | Distribution moments | Standard deviation |

### Intraclass correlation

To assess reliability, we calculated different intraclass correlation coefficients (ICCs). For the split-half analyses, we estimated the ICC(2,1) (Equation 2), evaluating the absolute agreement between measurements (Shrout & Fleiss, 1979). The Spearman-Brown correction (Equation 4) was applied to correct for the reduced number of trials in each half of the data (Brown, 1910; Spearman, 1910).

For test-retest reliability, i.e., developmental stability from 6 to 12 months (Figure S2), the ICC(3,1) was computed (Equation 3), evaluating the consistency between measurements. Using the consistency version also mitigates the effect of different time windows between the two sessions for some ROIs.

$$\text{ICC}(2,1) = \frac{MS_R - MS_E}{MS_R + (k-1)MS_E + \frac{k(MS_C - MS_E)}{n}} \tag{2}$$

$$\text{ICC}(3,1) = \frac{MS_R - MS_E}{MS_R + (k-1)MS_E} \tag{3}$$

With:

- $MS_R$ the mean square for rows (participants)
- $MS_C$ the mean square for columns (splits)
- $MS_E$ the mean square error (residual)
- $k$ the number of measurements (e.g., splits or sessions)
- $n$ the number of participants

$$ICC_{sb} = \frac{2 * ICC_{half}}{1 + ICC_{half}} \tag{4}$$

To compute ICCs and their confidence intervals, we used the `icc_corr` function of the irrNA package (v. 0.2.3) in R (Team, 2021). We used the definitions of Cicchetti (1994) to verbally classify ICC magnitudes as *poor* ($<0.4$), *fair* ($\geq 0.4$, $<0.6$), *good* ($\geq 0.6$, $<0.75$), and *excellent* ($\geq 0.75$).

### Comparison of reliabilities between feature sets

In total, we extracted eight feature sets: Face, MMN, VEP, and Spectral, derived from the original HBCD-MADE pipeline, which we extended by the microstate feature sets MS Parameters, MS Matrices, and MS Information, as well as the catch22 feature set. Comparing the reliabilities of these different feature sets is challenging. Features derive from the same or different experiments and exhibit various degrees of dependency within and between sets, which are hard to capture in a statistical model. Furthermore, each set comprises a different number of features, with naturally different proportions of reliable and unreliable features. We therefore compare the reliabilities between feature sets descriptively and leverage several methods to compare them from different viewpoints.

First, we compared raw ICC distributions between feature sets and computed relevant quantiles. Second, we performed a feature selection and evaluated the most reliable features on the independent validation data set. Third, we computed discriminability as a nonparametric measure of reliability. Lastly, we used best-of-$m$ curves (rarefaction) to compare ICCs between sets of different sizes.

### *Consensus voting feature selection*

For feature selection, we determined the best eight features per feature set on the discovery data set, enabling us to compare sets of equal size on the independent validation data set. For this, we first applied hard criteria for a feature to be included in the candidate list. First, all three ICCs of a feature (both split-half ICCs and the test-retest ICC) needed to be significantly greater than zero ($p < 0.05$, uncorrected for multiple comparisons). Second, the point estimates of both split-half ICCs needed to exceed 0.4, the criterion for fair reliability (Cicchetti, 1994). Test-retest ICCs were not subjected to this additional criterion, as they were usually distributed within the poor range. The features meeting these criteria were then ranked by their ICCs from best to worst, separately for the two split-half ICCs and the test-retest ICC. These three rankings were then combined using a weighted Borda count (Emerson, 2013), with the score $S_i$ of each feature calculated using Equation 5. The best eight features were retained for further analyses. For feature sets with only few features (VEP: 9, MS Information: 8), this selection was hardly selective; for MS Information, only six features met the inclusion criteria, all of which were retained.

$$S_i = \sum_k w_k \, r_{i,k}, \qquad w_k = \begin{cases} 1/4, & k = (\text{split-half, ses-V03}) \\ 1/4, & k = (\text{split-half, ses-V04}) \\ 1/2, & k = (\text{test-retest, ses-V03/V04}) \end{cases} \tag{5}$$

### *Discriminability*

We assessed discriminability (Bridgeford et al., 2021), a nonparametric reliability measure that quantifies how consistently repeated measurements of the same participant are more similar to one another than to measurements from different participants. We estimated discriminability separately for each feature set across the full discovery data set of both sessions using the `discr.stat` function of the mgc package (v. 2.0.2), excluding participants with only one session. For each feature set and feature, values were first z-score normalized to prevent single features from dominating the estimation of discriminability. For catch22 features, z-score normalization was performed on top of the robust-sigmoid-normalized data. We used Euclidean distances on the z-score normalized data to compute pairwise distances. The discriminability metric then quantifies the probability that two measurements of the same participant are more similar than measurements of two different participants (Equation 6). Discriminability ranges from 0.5 (chance level) to 1 (perfect discriminability).

$$\text{discriminability} \sim P(d_{i1,i2} < d_{ip,jp}) \tag{6}$$

The simplified formula indicates the logic of discriminability, with $d_{i1,i2}$ denoting the distance between the two measurements of the same participant $i$, and $d_{ip,jp}$ the distance between measurement $p$ of participant $i$ and that of a different participant $j$. One discriminability value is computed across participants for each feature set.

### *Best-of-m curves*

To further compare the most reliable features per feature set, we calculated best-of-$m$ curves (Dodge et al., 2019; Tang et al., 2020), known as rarefaction in ecology (Sanders, 1968). Best-of-$m$ curves allow comparing feature sets despite their different sizes. We estimated best-of-$m$ curves empirically for different feature budgets $m$ (i.e., the number of features compared per feature set) over 5,000 iterations each. In each iteration, $m$ features were randomly sampled without replacement from the feature set, and the highest (atanh-transformed) ICC among them entered the mean for this $m$ and feature set. The means were then back-transformed (tanh) to the ICC scale. The computation was performed separately for the split-half reliabilities of each session and for the test-retest reliabilities. Feature sets can only be compared at the same feature budget $m$.

## Data availability

Data were obtained from the Healthy Brain and Child Development (HBCD) Study (https://hbcdstudy.org/), held in the NIH Brain Development Cohorts (NBDC) Data Hub. This report used HBCD Data Release [2.0.1] (DOI: 10.5281/zenodo.19702295). HBCD data are available to qualified researchers through a Data Use Certification via the NBDC Data Hub. The authors did not have special access privileges.

## Code availability

All analysis code is available at https://github.com/kesslerr/BEND.

## Author contributions

**R.K.:** Conceptualization, Formal analysis, Methodology, Project Administration, Resources, Software, Validation, Visualization, Writing – original draft, Writing – review & editing

**M.A.S.:** Conceptualization, Resources, Writing – review & editing

All authors read and approved the final manuscript.

## Funding

Not applicable.

## Competing interests

The authors declare no competing interests.

## Ethics statement

Not applicable.

## Acknowledgements

Data used in the preparation of this article were obtained from the HEALthy Brain and Child Development (HBCD) Study, held in the NIH Brain Development Cohorts Data Sharing Platform. This is a multisite, longitudinal study designed to recruit approximately 7,000 families and follow them from pregnancy to early childhood.

The HBCD Study is supported by the NIH and additional federal partners under award numbers U01DA055352, U01DA055353, U01DA055366, U01DA055365, U01DA055362, U01DA055342, U01DA055360, U01DA055350, U01DA055338, U01DA055355, U01DA055363, U01DA055349, U01DA055361, U01DA055316, U01DA055344, U01DA055322, U01DA055369, U01DA055358, U01DA055371, U01DA055359, U01DA055354, U01DA055370, U01DA055347, U01DA055357, U01DA055367, U24DA055325, and U24DA055330. A full list of supporters is available at Federal Partners-HBCD Study.

A full list of participating sites is available at Study Sites-HBCD Study. HBCD Study Consortium investigators designed and implemented the study and/or provided data but did not necessarily participate in the analysis or writing of this report. This manuscript reflects the views of the authors and may not reflect the opinions or views of the NIH or the HBCD Study Consortium investigators.

The HBCD dataset grows and changes over time. The HBCD data used in this report came from 10.5281/zenodo.19702295. DOIs can be found at https://doi.org/10.5281/zenodo.19702295, corresponding to version 2.0.1.

# Supplementary Material

## Data set description

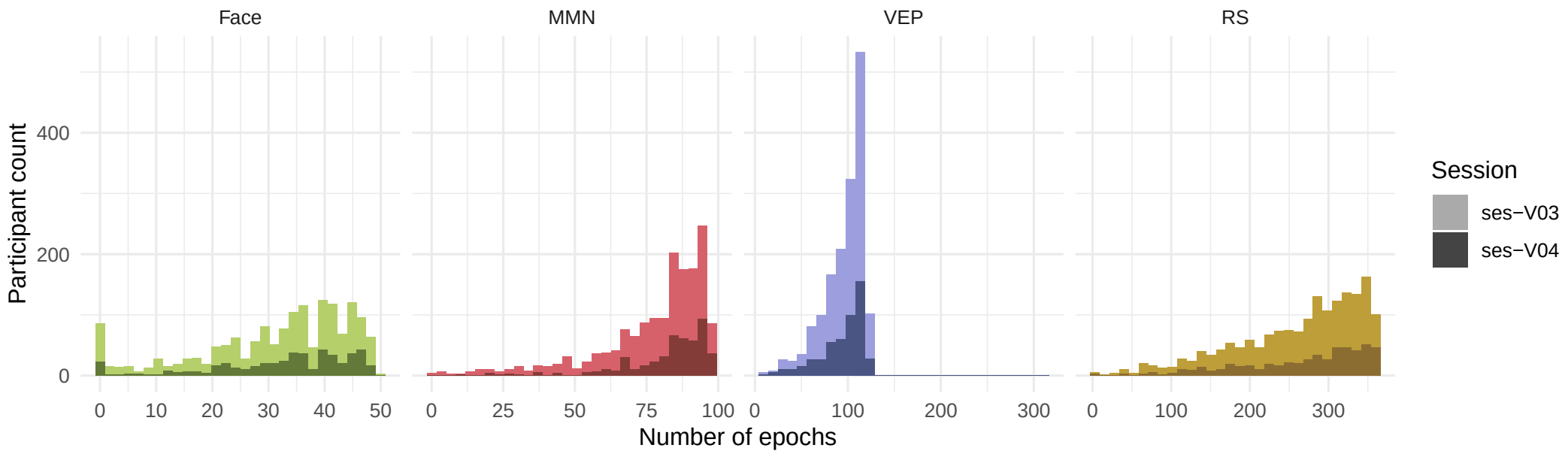

Figure S1: Number of epochs per participant and experiment. For each experiment (horizontal panels) and experimental session (luminance-coded), the number of available epochs after preprocessing is illustrated. The number of epochs for RS corresponds to consecutive 1-second segments.

Table S1: Demographics by experiment and session.

| Task | Session | N | Females | Males | Mean age (months) | SD age (months) |
| --- | --- | ---: | ---: | ---: | ---: | ---: |
| Face | ses-V03 | 948 | 453 | 495 | 6.6 | 1.6 |
| Face | ses-V04 | 442 | 209 | 233 | 12.7 | 1.5 |
| MMN | ses-V03 | 1082 | 527 | 555 | 6.6 | 1.6 |
| MMN | ses-V04 | 473 | 223 | 250 | 12.7 | 1.5 |
| RS | ses-V03 | 1139 | 552 | 587 | 6.6 | 1.6 |
| RS | ses-V04 | 512 | 247 | 265 | 12.6 | 1.5 |
| VEP | ses-V03 | 1085 | 519 | 566 | 6.6 | 1.6 |
| VEP | ses-V04 | 478 | 226 | 252 | 12.7 | 1.5 |

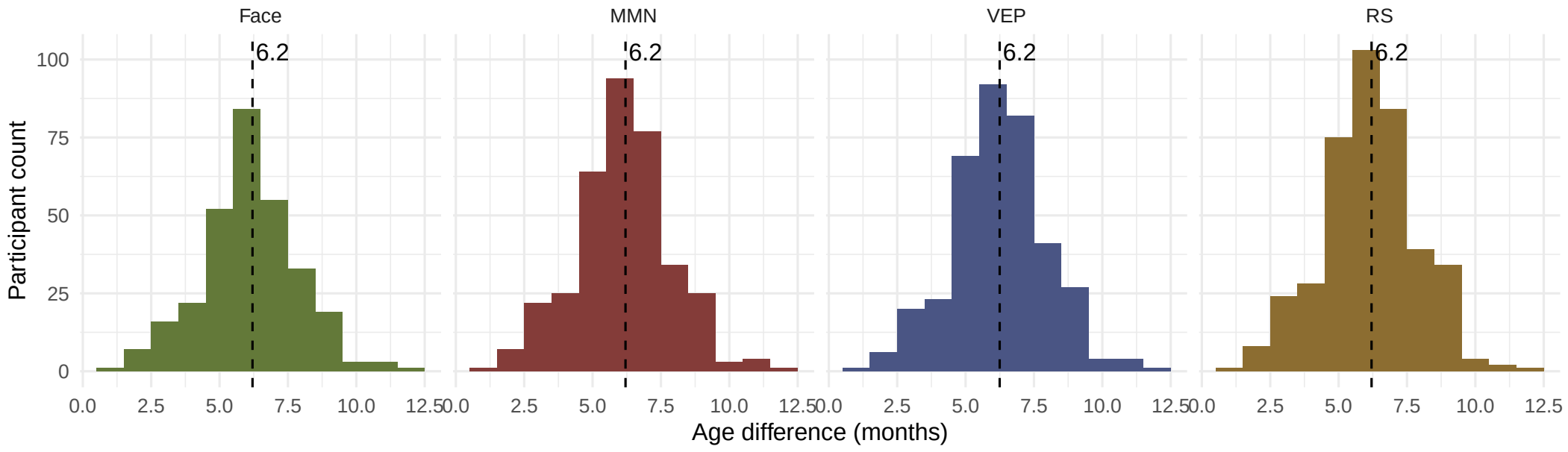

Figure S2: Interval between experimental sessions. For each experiment (horizontal panels), the time interval (x axes) between sessions ses-V03 and ses-V04 is illustrated.

## ERP amplitude-related features

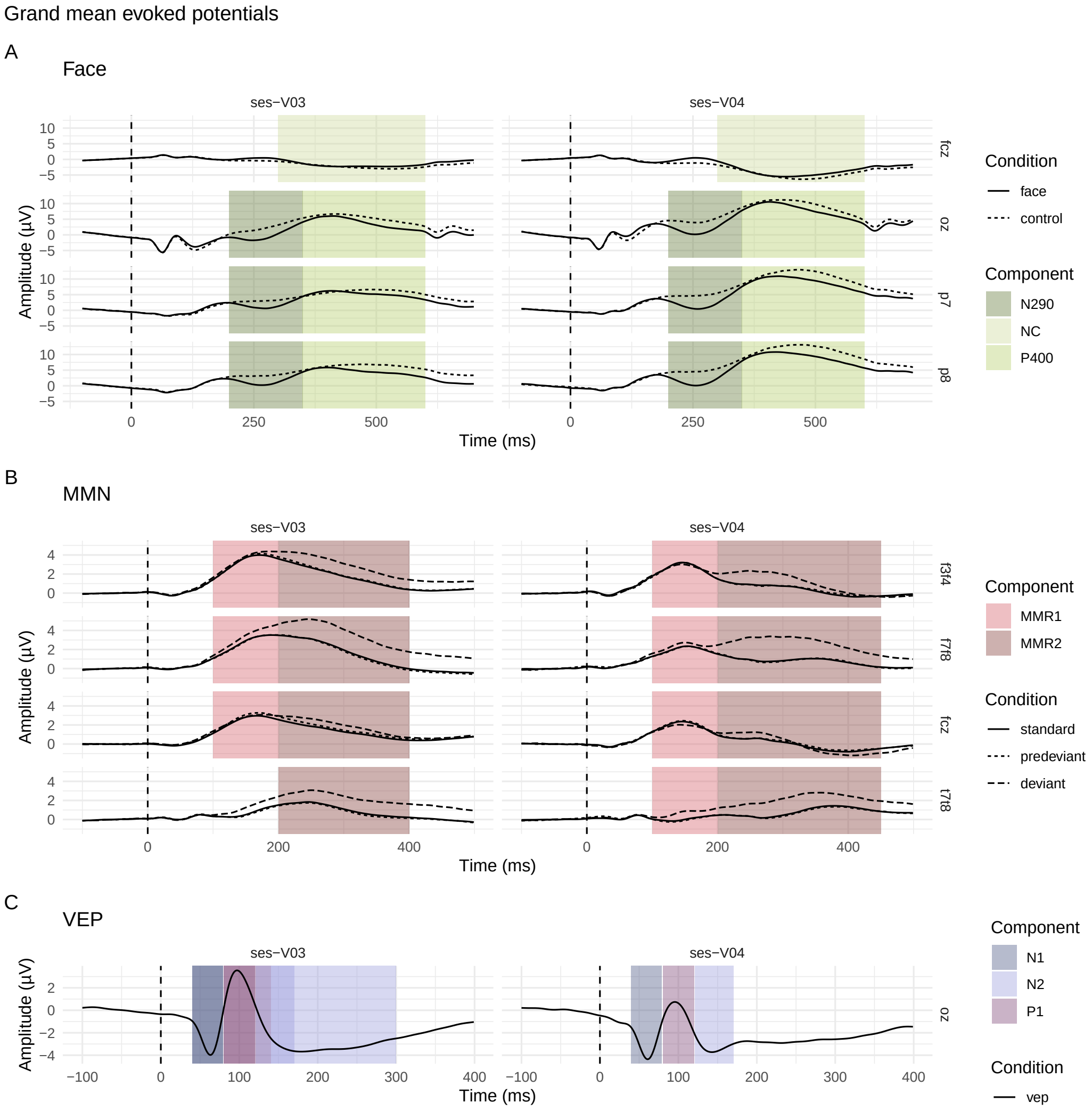

Figure S3: Grand mean evoked potentials. A: Face experiment. B: MMN experiment. C: VEP experiment. The group-level ERPs are shown for each condition (line style) and ROI (vertical facets). The predefined time windows of each ERP component, from which the mean amplitudes were calculated, are indicated by colored shading and can vary between sessions. Note that the time windows also vary within ses-V03 of the VEP experiment.

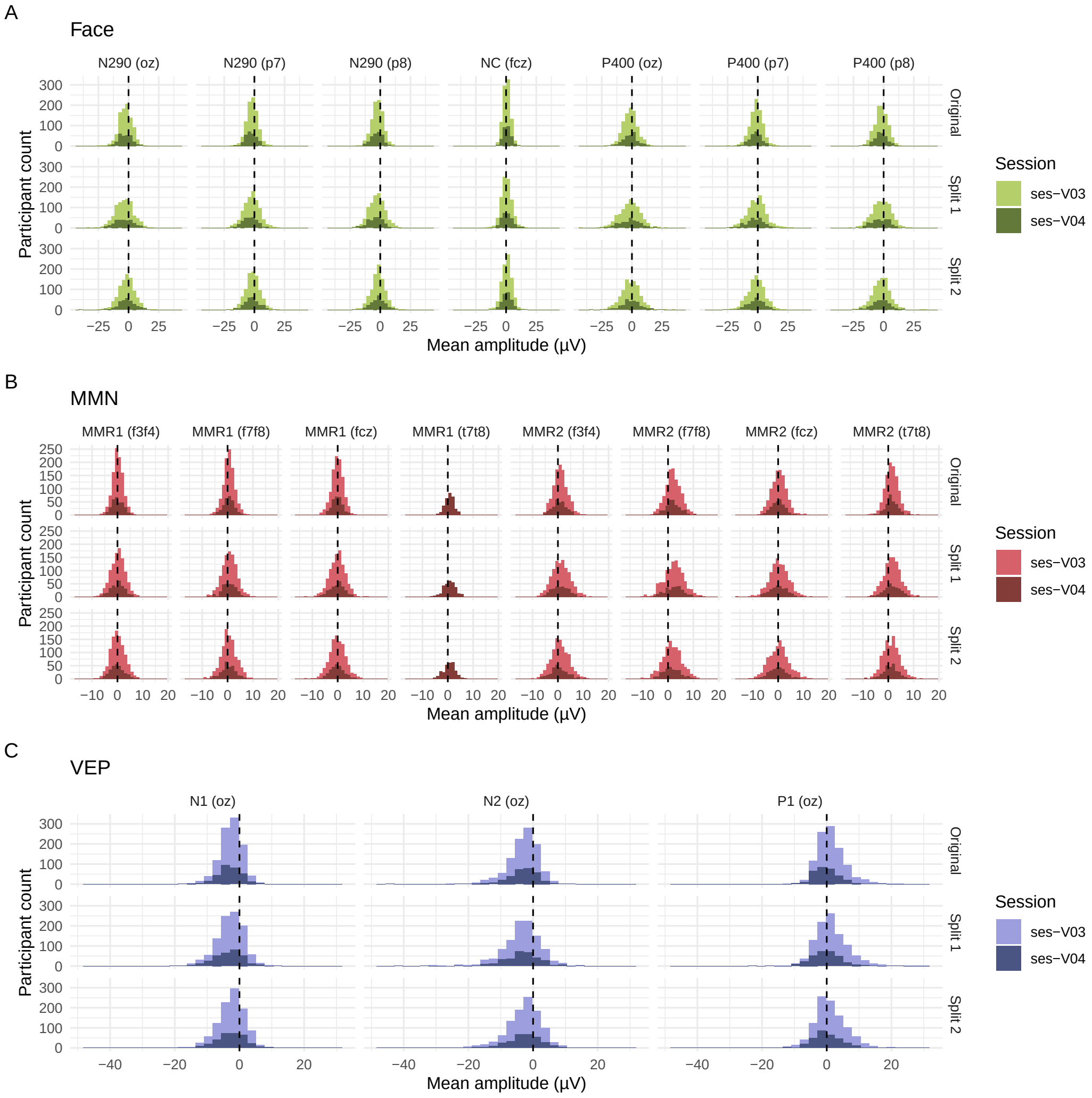

Figure S4: Distribution of ERP mean amplitudes. A: Face experiment. B: MMN experiment. C: VEP experiment. For each experimental session (luminance-coded), each combination of ERP and ROI (horizontal facets), and each data split (vertical facets), the extracted mean amplitudes across participants are shown (x axes).

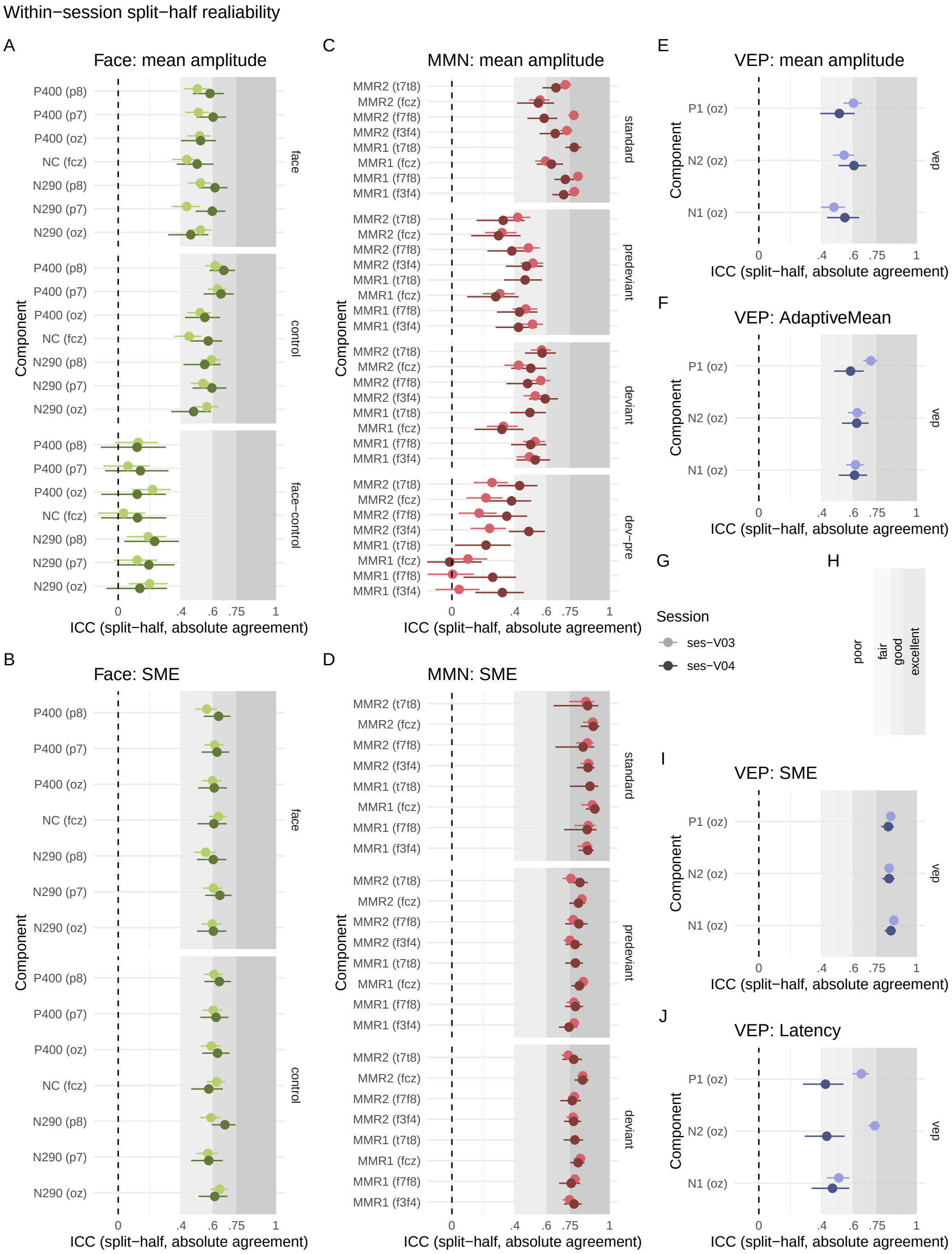

Figure S5: Split-half reliability (Equation 2) of ERP attributes. A,B: Face experiment. C,D: MMN experiment. E,F,I,J: VEP experiment. A,C,E: Mean amplitude. B,D,I: SME. G: Light color within all plots codes ses-V03, dark color codes ses-V04. H: Shaded bands categorize the ICC magnitude according to Cicchetti (1994) into poor, fair, good, and excellent reliability. F: VEP adaptive mean amplitude. J: VEP peak latency. The estimated ICC(2,1) and its 95% confidence interval between the two splits of the same session are plotted (x axes) for each experimental condition (vertical panels) and combination of ERP and ROI (y axes). All values were corrected using the Spearman-Brown prophecy formula to estimate the reliability of the full session based on the split-half reliability (Equation 4).

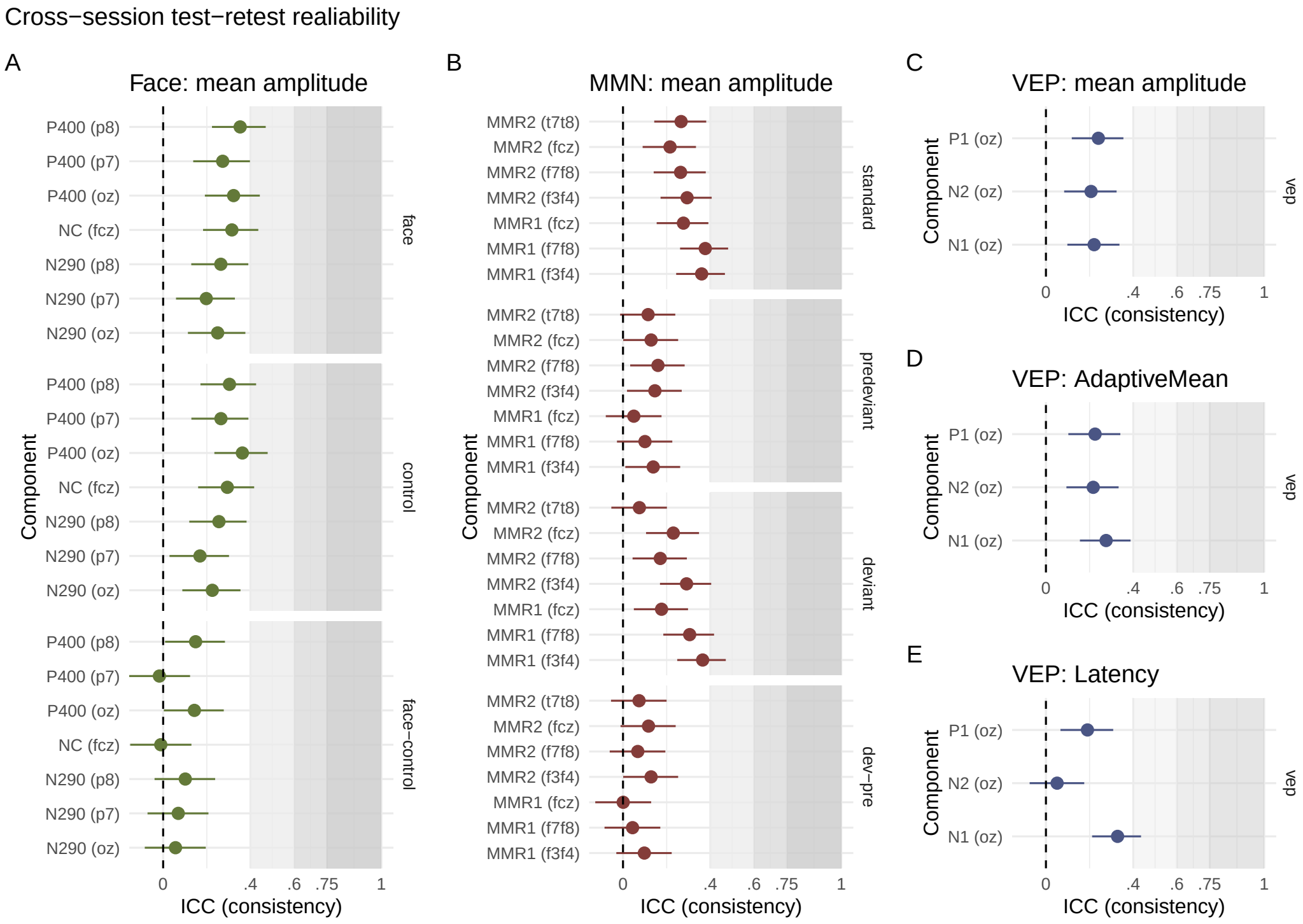

Figure S6: Test-retest reliability across sessions (i.e., long-term stability) of ERP attributes (Equation 3). A: Face experiment. B: MMN experiment. C–E: VEP experiment. A–C: Mean amplitude. D: Adaptive mean amplitude. E: Peak latency. The estimated ICC(3,1) and its 95% confidence interval between the two sessions (ses-V03 and ses-V04) are plotted (x axes) for each experimental condition (vertical facets) and combination of ERP and ROI (y axes).

## RS power-spectral features

Table S2: Infant EEG frequency bands (Georgieva et al., 2020).

| Band | Lower bound (Hz) | Upper bound (Hz) |
| --- | ---: | ---: |
| Delta | 1 | 3 |
| Theta | 3 | 6 |
| Alpha | 6 | 9 |
| Beta | 9 | 20 |
| Gamma | 20 | 50 |

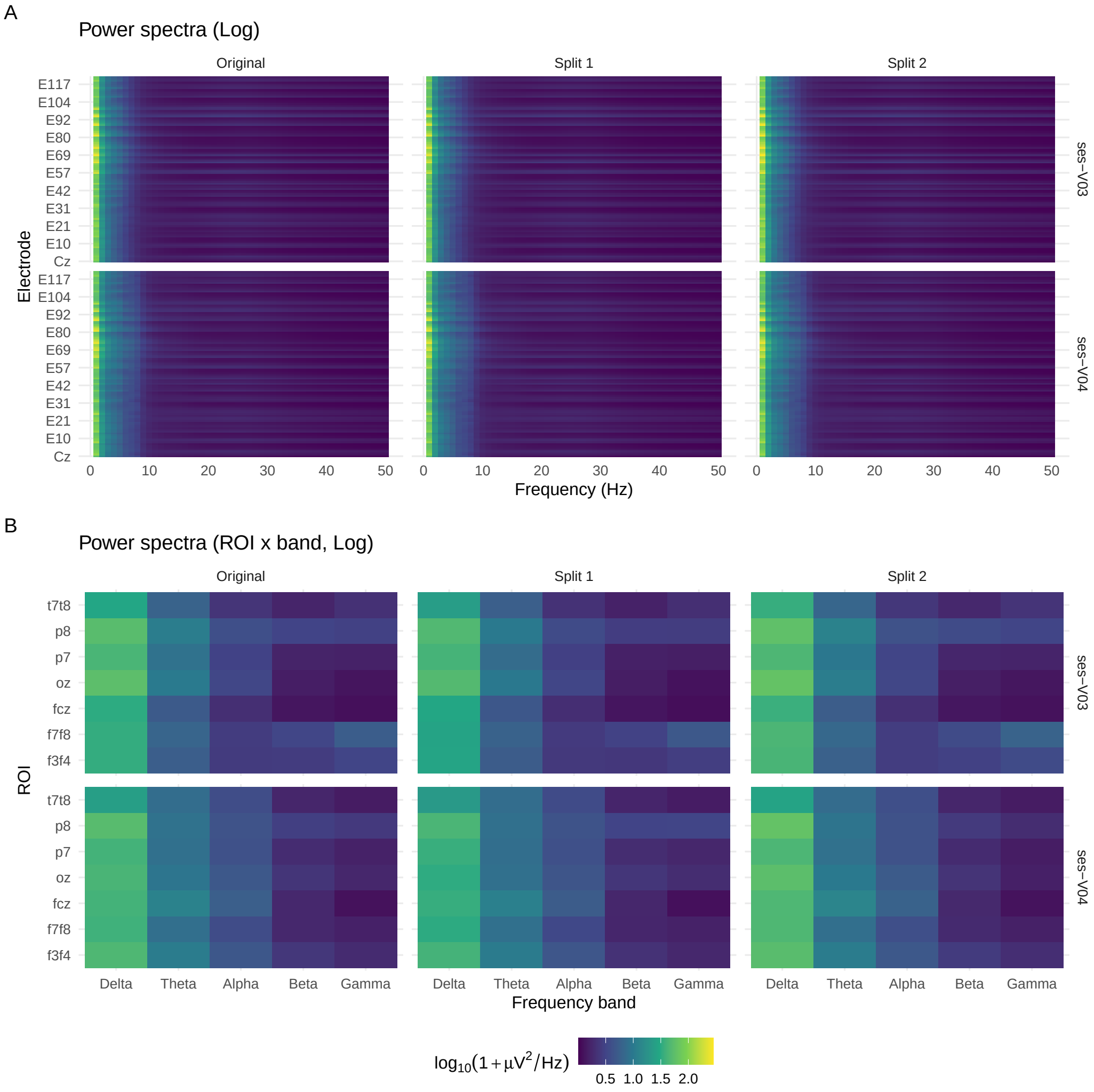

Figure S7: Power-spectral EEG features. A: Group power spectra for each electrode (y axes), frequency bin (x axes), and data split (horizontal panels) for both sessions (vertical panels). The log(1+x)-transformed power (Equation 1) is color-coded. B: Power spectra averaged per frequency band (x axes, Table S2) and ROI (y axes).

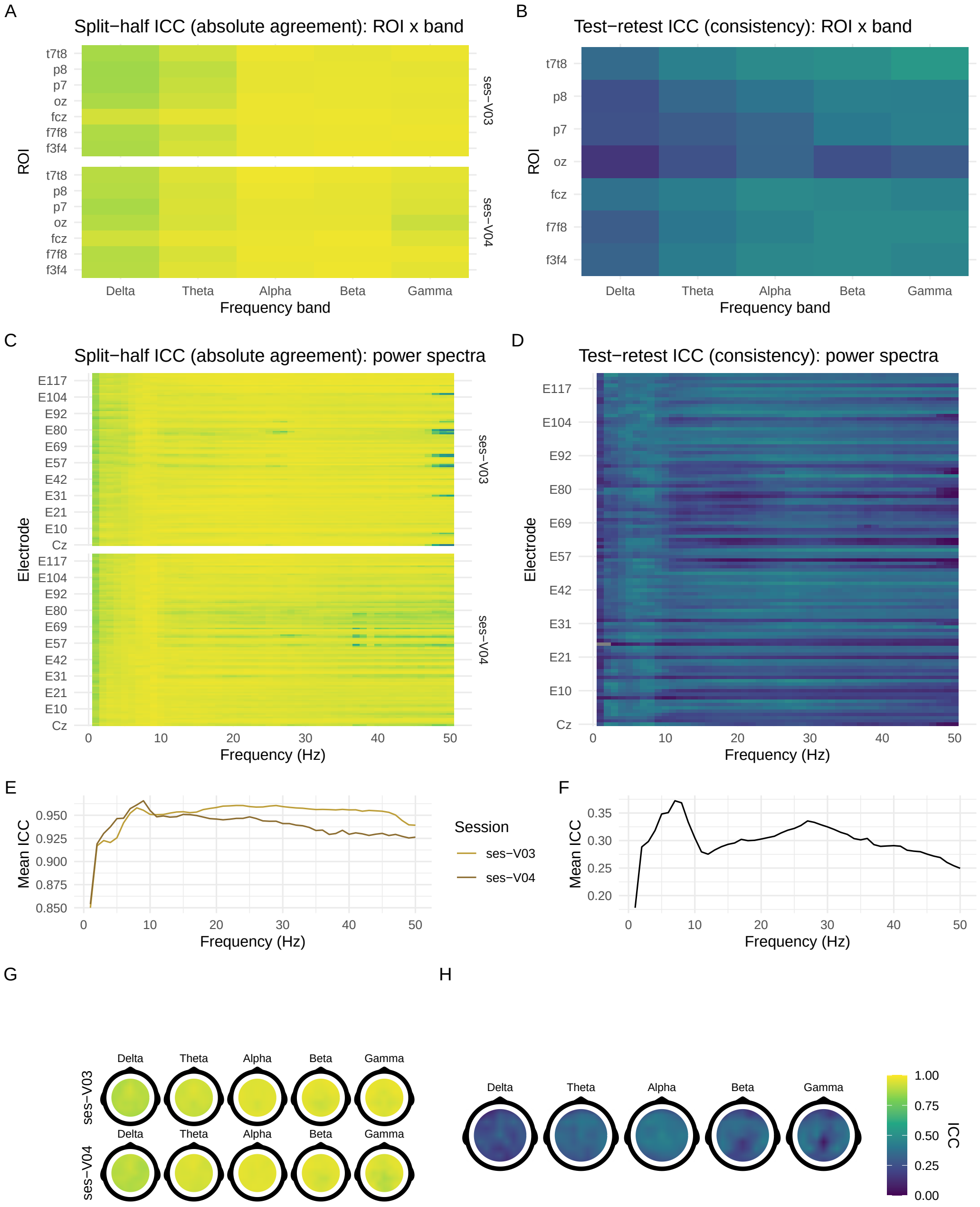

Figure S8: Reliability of power-spectral features. Left panels: split-half reliabilities. Right panels: test-retest reliabilities. A&B: Reliabilities per frequency band and ROI. C&D: Reliabilities for each electrode and 1-Hz frequency bin. Cells correspond to those in Figure S7. ICCs are color-coded. E&F: Average ICCs across electrodes for each frequency bin. Line color indicates the experimental session. G&H: Average ICCs across frequency bins within a frequency band (Table S2) for each electrode.

# Microstates

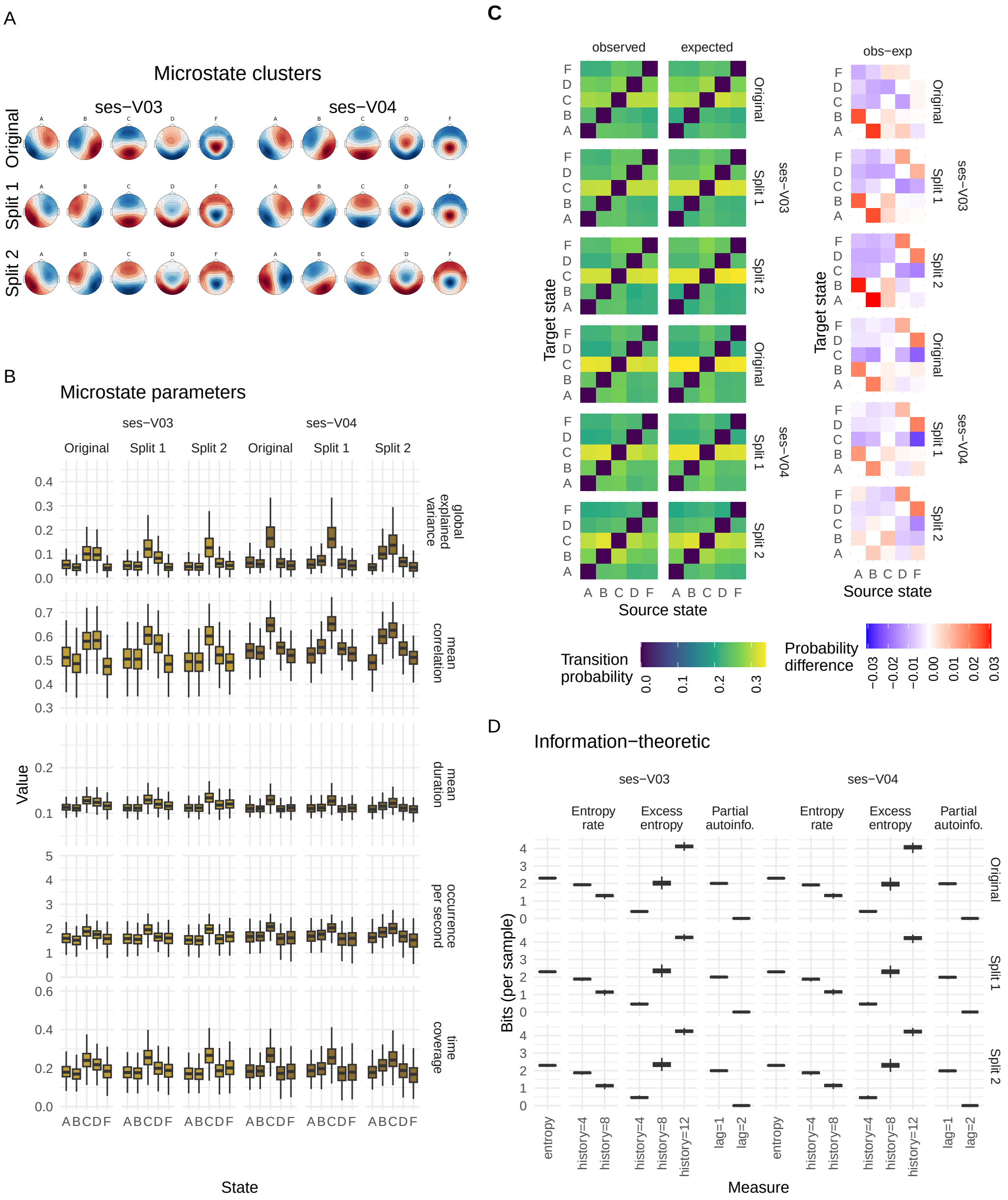

Figure S9: Group microstate results. A: Microstate group clusters for each session and data split. Five microstates were chosen (labeled A, B, C, D, and F). Microstates are invariant to polarity; therefore, the red and blue color scale is arbitrary. B: Estimates of microstate parameters (y panels: global explained variance, mean correlation, mean duration, occurrence per second, time coverage) and states (x axes) for different sessions and data splits (horizontal panels). Boxes indicate the 0.25, 0.5, and 0.75 quantiles of the parameter distribution across participants. Whiskers indicate the 0.1 and 0.9 quantiles. No outliers are shown. C: Average transition probabilities across sessions and data splits (vertical panels) for the observed probabilities (left panel), expected probabilities (middle panel), and their difference (right panel). Probabilities are color-coded. D: Distribution of information-theoretic features across participants. For different sessions (horizontal panels) and data splits (vertical panels), entropy, entropy rate and excess entropy at different history lengths, and partial autoinformation at different lags are illustrated. Boxplots describe the data distribution across participants and follow the same logic as in B.

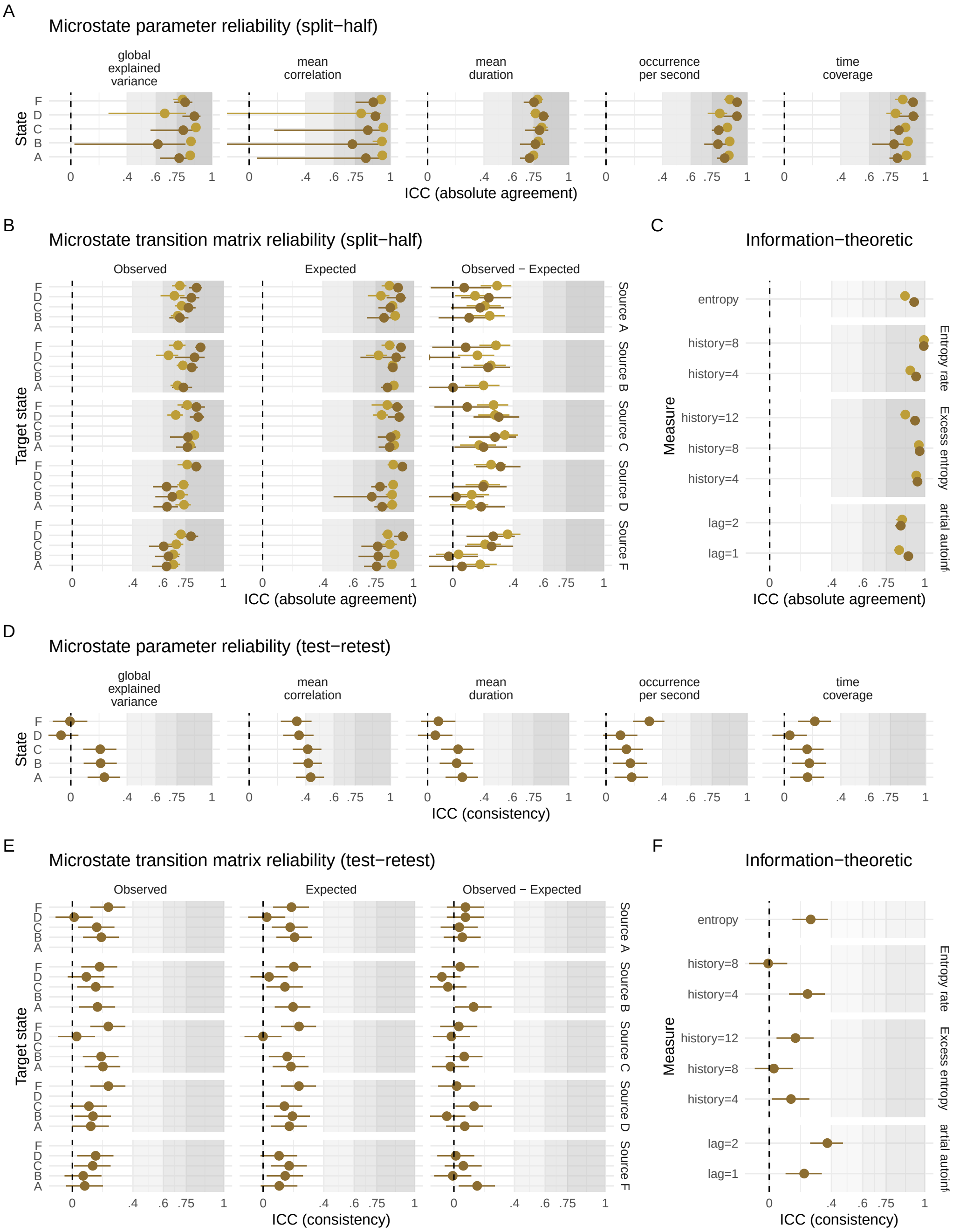

Figure S10: Microstate reliability. ICCs (x axes) are illustrated with their 95% confidence intervals. A-C: Split-half reliabilities (ICC(2,1)), with sessions luminance-coded (lighter color: ses-V03, darker color: ses-V04). D-F: Test-retest reliabilities (ICC(3,1)). A&D: Microstate parameter reliabilities for different parameters (horizontal panels) and states (y axes). B&E: Reliabilities of transition probabilities, for different transition matrices (horizontal panels), and source (vertical panels) and target states (y axes). C&F: Reliabilities of information-theoretic features of the microstate sequences.

## catch22 features

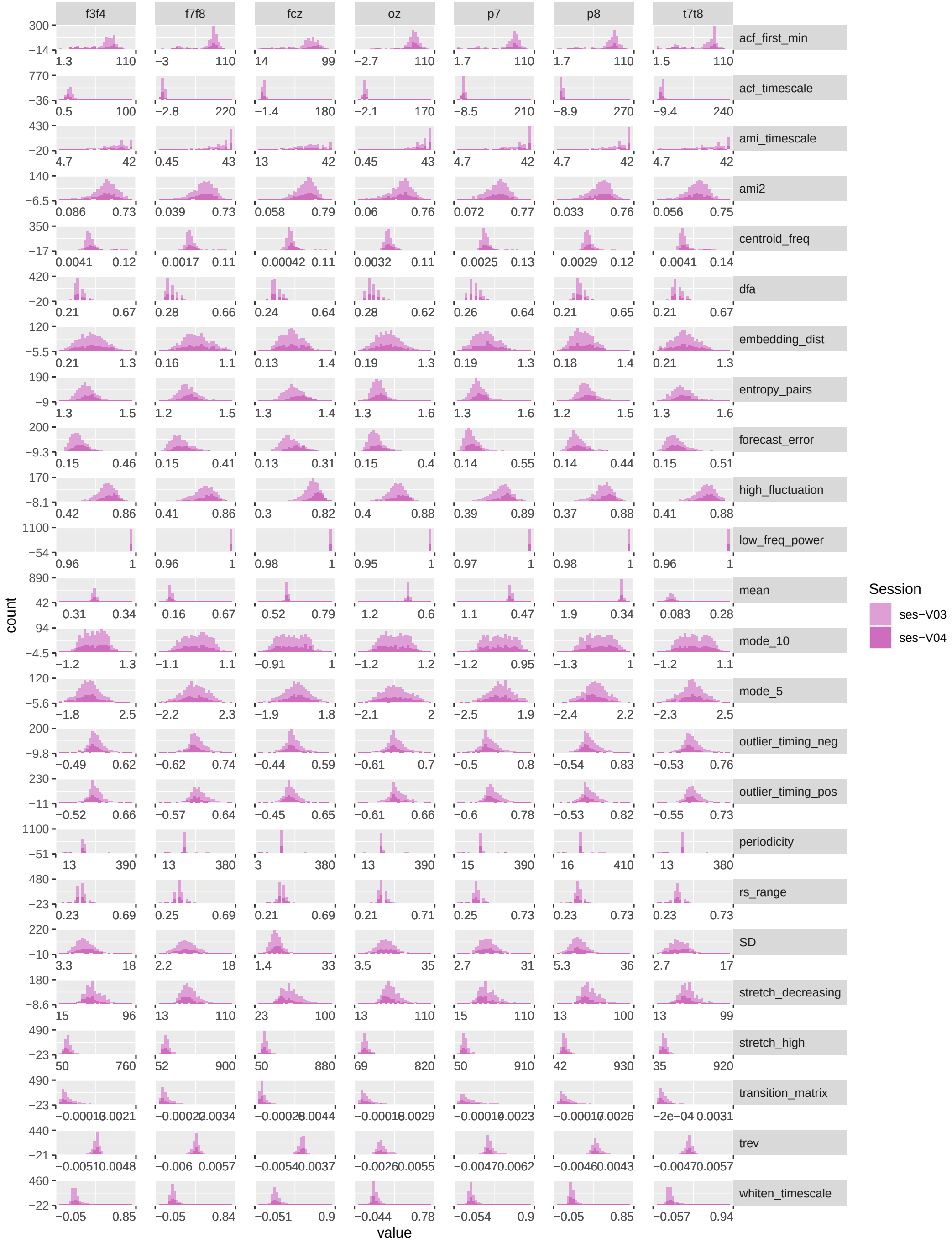

Figure S11: Catch22 feature distribution. For each catch22 feature (y panels) and ROI (x panels), the feature distribution across participants is shown on the x axis. Sessions are luminance-coded. Note that these are the raw features before robust sigmoid normalization (Fulcher et al., 2013). Table 3 provides long names and explanations of the feature abbreviations.

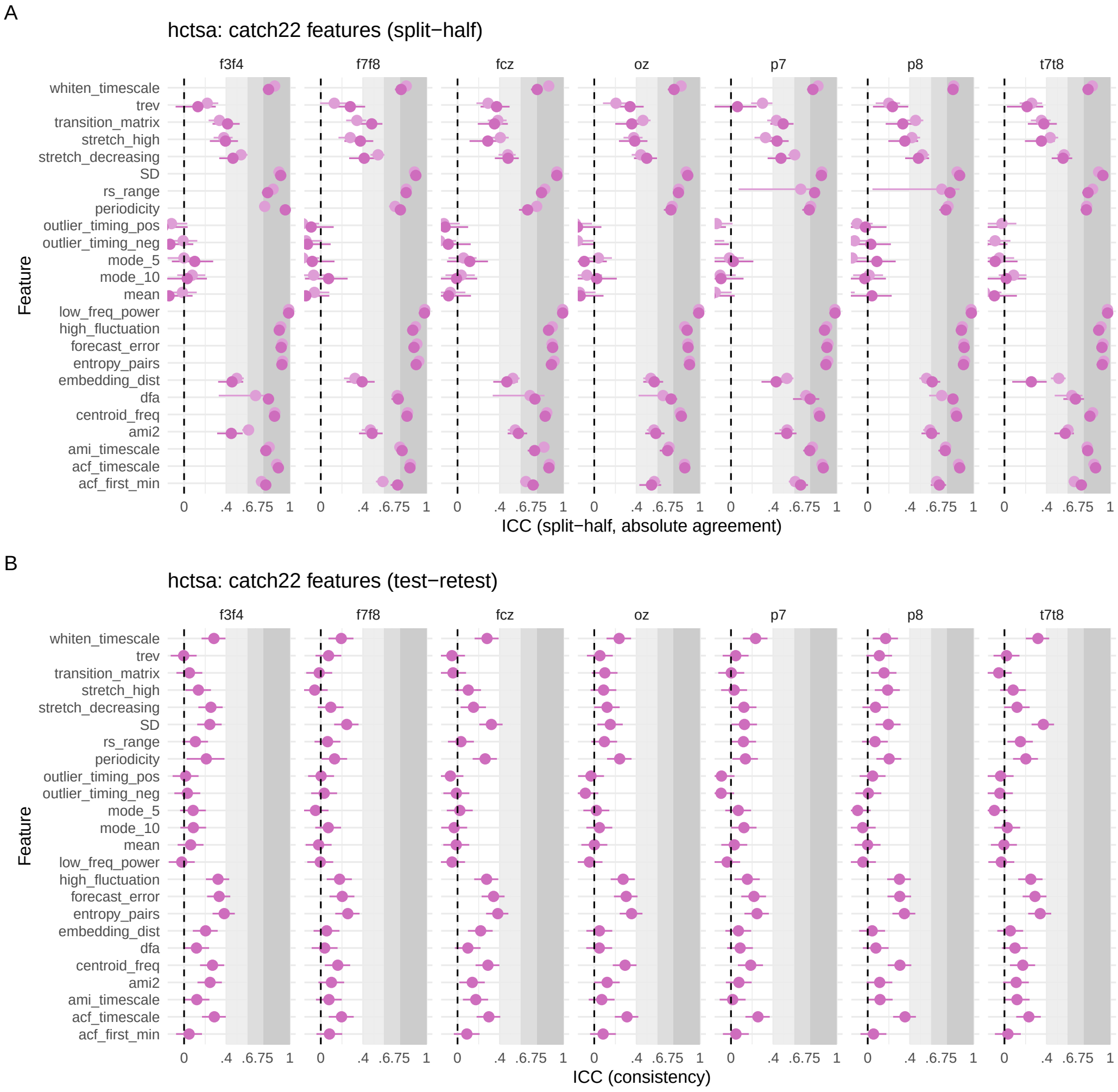

Figure S12: Catch22 feature reliability. A: Split-half reliabilities, with sessions luminance-coded (lighter color: ses-V03, darker color: ses-V04). B: Test-retest reliabilities. A&B: ICCs and their 95% confidence intervals (x axes) are illustrated for all features (y axes) and ROIs (horizontal panels). Note that ICCs were calculated on the robust-sigmoid-normalized features (Fulcher et al., 2013). Table 3 provides long names and explanations of the feature abbreviations.